\documentclass[aps,prb,reprint,superscriptaddress]{revtex4-2}
\usepackage{amsmath}
\usepackage{amssymb}
\usepackage{graphicx}
\usepackage{hyperref} 
\usepackage{bm}
\usepackage{epstopdf}
\usepackage{epsfig}
\usepackage{comment}
\usepackage{color}
\usepackage{float}
\usepackage{braket} 
\usepackage{booktabs}
\usepackage{dcolumn}
\usepackage{placeins}

\begin{document}
	\title{Interlayer Coupling as a Tuning Knob for Quadrupole Topology and Nodal Transitions in Stacked Benalcazar–Bernevig–Hughes Lattices}
	\author{Jiaqin Geng}
\author{Yaqiong Gao}
\author{Shan Li}
\author{Yuan Li}
	\email{liyuan@hdu.edu.cn}
\author{Ruixue Li}
	\affiliation{Department of Physics, Hangzhou Dianzi University, Hangzhou, Zhejiang 310018, China}

	\begin{abstract}
We investigate interlayer-coupling-driven topology and longitudinal transport in a three-dimensional stacked Benalcazar–Bernevig–Hughes (BBH) lattice. Analytical bulk-gap-closing conditions delineate the insulating regions and the higher-order Dirac semimetallic regimes, the latter hosting either one or two pairs of bulk nodes. Using the momentum-resolved quadrupole invariant, rod spectra, and transverse probability distributions, we establish the correspondence between nontrivial momentum slices and hinge-localized states, and show how the additional node pair reorganizes their momentum support. For representative finite samples along parameter paths originating from either higher-order topological or trivial insulators, the one-pair and two-pair semimetallic regimes exhibit low-energy conductance plateaus near $2e^2/h$ and $4e^2/h$, respectively. We further identify a mapping onto an existing topolectrical platform, which provides a route to testing the predicted spectral and boundary-state evolution. These results connect interlayer-controlled nodal transitions, higher-order boundary states, and the transport response within a single lattice model.
\end{abstract}
\date{\today}
	\maketitle
    \raggedbottom
	
	\section{Introduction}
\label{sec:introduction}
The bulk--boundary correspondence connects bulk topology to boundary phenomena in topological phases of matter. Conventional topological insulators host protected states on boundaries of codimension one, such as edges in two dimensions and surfaces in three dimensions~\cite{Hasan2010,Qi2011}. Higher-order topological insulators extend this correspondence to corner or hinge states that can coexist with gapped edges or surfaces~\cite{BBH2017Science,Langbehn2017,Song2017,Schindler2018HOTI}. Crystalline symmetries provide a framework for classifying these phases and relating their bulk invariants to boundary signatures~\cite{Geier2018,Khalaf2018,Trifunovic2019}.

The Benalcazar--Bernevig--Hughes (BBH) model provides a minimal setting for studying quadrupole topology~\cite{BBH2017Science,BBH2017PRB}. Under appropriate symmetry and filling conditions, its quadrupole phase exhibits a quantized electric quadrupole moment, topological edge polarization, and fractional corner charges~\cite{BBH2017Science,BBH2017PRB,Benalcazar2019Corner}. Nested Wilson loops characterize the topology through Wannier-sector polarizations, while competing intracell and intercell hoppings control the transition between topological and trivial regimes. Quadrupole boundary physics has been demonstrated in microwave resonator arrays, mechanical metamaterials, and electrical circuits~\cite{Peterson2018,SerraGarcia2018,Imhof2018}. Related higher-order boundary states have also been observed in photonic and acoustic structures and in bismuth~\cite{Noh2018,Xue2019,Ni2019Acoustic,Schindler2018Bi}. Recent work has further examined how subsymmetry-preserving perturbations selectively protect corner and hinge states in BBH-based insulating and semimetallic systems~\cite{Kang2026}.

Extending higher-order topology to semimetals brings bulk band crossings and lower-dimensional boundary states into the same framework. Unlike the fully gapped bulk of an insulator, a semimetal requires a momentum-resolved description of its nodal structure and associated topology~\cite{Armitage2018}. Lin and Hughes introduced topological quadrupolar semimetals through three-dimensional extensions of quadrupole insulators~\cite{Lin2018}. Subsequent studies established higher-order Fermi arcs in Dirac semimetals and the coexistence of surface and hinge Fermi arcs in higher-order Weyl semimetals~\cite{Wieder2020,Wang2020Weyl,Ghorashi2020}. Experimental and circuit-based studies have extended these ideas across acoustic, photonic, and topolectrical platforms~\cite{Wei2021,Ni2021Circuit,Zheng2022,Wang2022}. More recently, higher-order nodal-line and nodal-surface semimetals have been realized in phononic and acoustic structures~\cite{Qiu2024,Ma2024}. A synthetic higher-order Dirac semimetal has also been explored through the parameter-dependent evolution of a two-dimensional acoustic higher-order topological insulator~\cite{Wang2025}. These developments highlight the connection between bulk nodes, the topology of gapped momentum slices, and the momentum support of hinge states.

Interlayer coupling provides a direct parameter for investigating this connection in layered systems. Recent theoretical work has shown that coupling and stacking first-order topological insulators can generate higher-order insulating and semimetallic phases~\cite{Liu2024}. In a stacked quadrupole lattice, the longitudinal momentum enters an effective in-plane hopping, producing a continuous family of two-dimensional BBH models~\cite{Lin2018}. Varying the interlayer coupling changes the trajectory of this hopping through the two-dimensional phase diagram. This construction allows us to examine how additional Dirac-node pairs reorganize the nontrivial momentum intervals and their associated hinge branches. We focus on this evolution and its transport consequences within the same lattice model.

Transport provides a complementary probe of higher-order boundary states, but their spectral existence alone does not determine conductance. Recent work has investigated multiple hinge Fermi arcs and two-terminal transport in higher-order nodal-line semimetals~\cite{Pal2025}. Photonic experiments have also demonstrated antichiral hinge propagation and spatial reconfiguration through changes in the number of layers~\cite{Peng2026}. These studies motivate examining how tunable boundary spectra affect propagation, while distinguishing classical-wave transmission from electronic conductance. In a phase-coherent electronic device, conductance depends on the transmission probabilities of propagating channels~\cite{Fisher1981,Buttiker1986,Ando1991,Khomyakov2005}. The momentum interval supporting a hinge band therefore differs from the energy window over which that band contributes to conduction. This distinction is particularly relevant for the narrow low-energy boundary bands of finite quadrupole systems.

In this work, we investigate interlayer-coupling-driven phase transitions in a three-dimensional stacked BBH lattice. Tuning the interlayer hopping reveals insulating regions and two distinct higher-order Dirac semimetallic regimes, which we denote HODSM-I and HODSM-II according to whether one or two pairs of bulk Dirac nodes are present. Analytical bulk-gap-closing conditions locate the boundaries between these regimes. We examine two representative parameter paths, one originating from a higher-order topological insulator and the other from a trivial insulator, and combine the momentum-resolved quadrupole invariant with rod spectra and transverse probability distributions to track how the emerging bulk nodes reorganize the momentum intervals that support hinge-localized states. Using the nonequilibrium Green's-function method, we then compute the longitudinal two-terminal conductance of finite systems along both paths and show that it provides a complementary, transport-level characterization of the same evolution. We also identify a correspondence with existing topolectrical platforms and propose component parameters for testing the predicted spectral and boundary-state evolution.

The paper is organized as follows. Section II introduces the lattice model and the methods used to characterize its topology, boundary states, and transport properties. Section III presents the bulk phase diagram, the correspondence between quadrupole topology and hinge states, and the longitudinal conductance, followed by a discussion of experimental connections and possible realization. Section IV summarizes the main results.

\section{MODEL AND THEORETICAL METHODS}
\subsection{Three-Dimensional Tight-Binding Model}

\begin{figure}[t]
    \centering
    \includegraphics[height=0.37\linewidth]{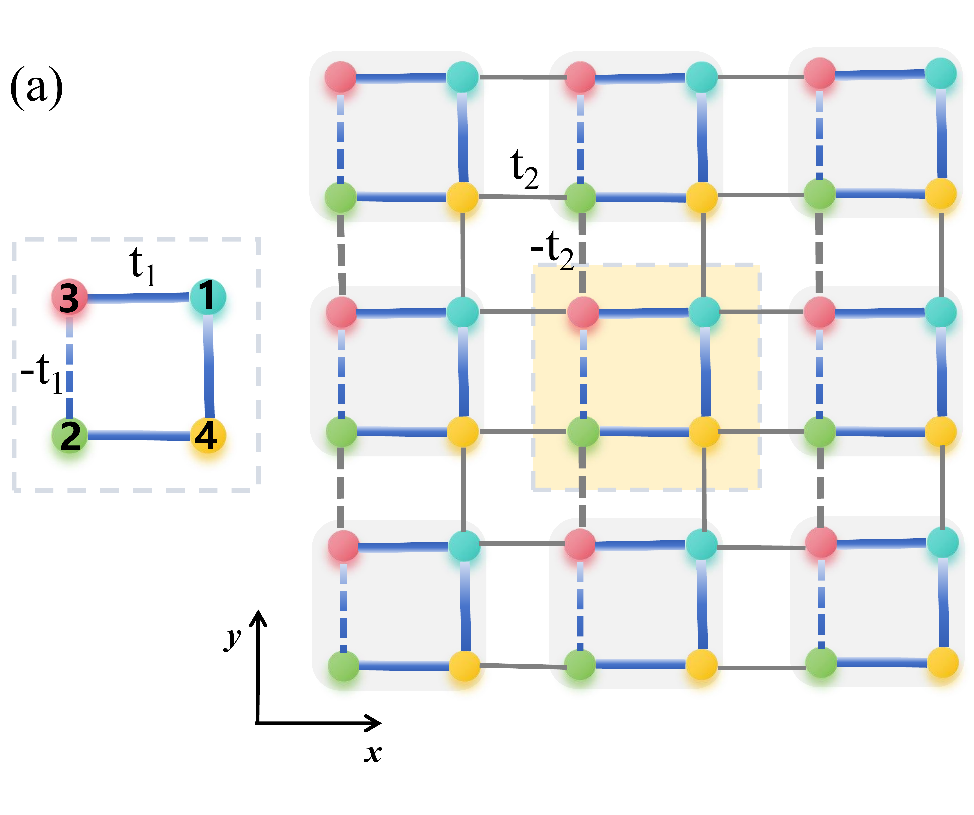}%
    \hfill
    \includegraphics[height=0.37\linewidth]{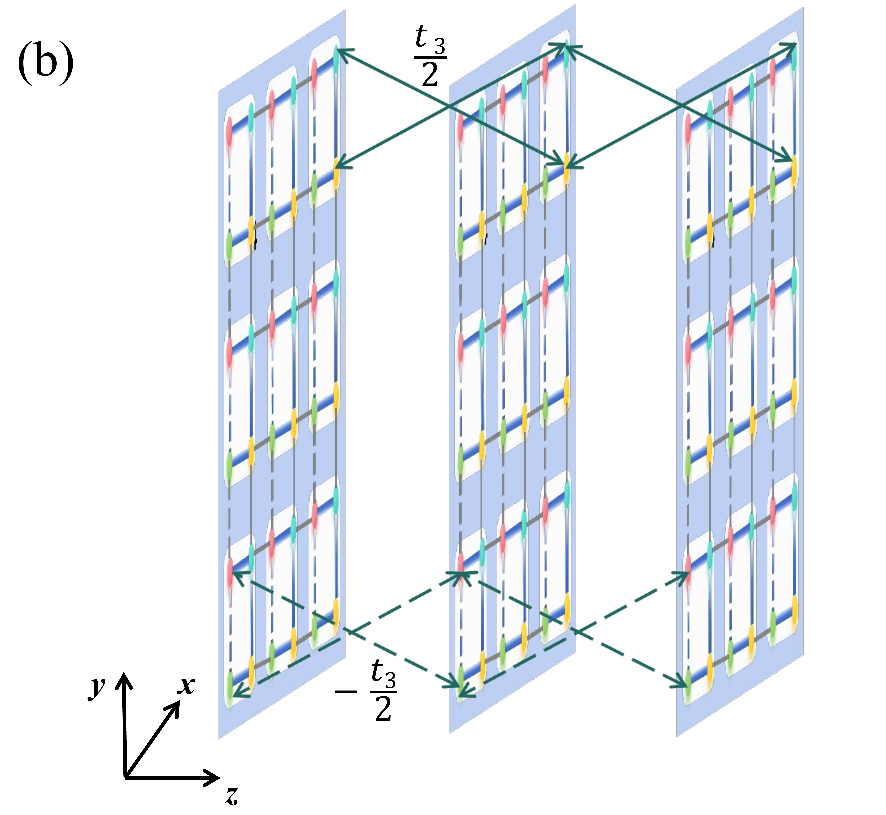}

    \par\vspace{2mm}
    \includegraphics[height=0.23\linewidth]{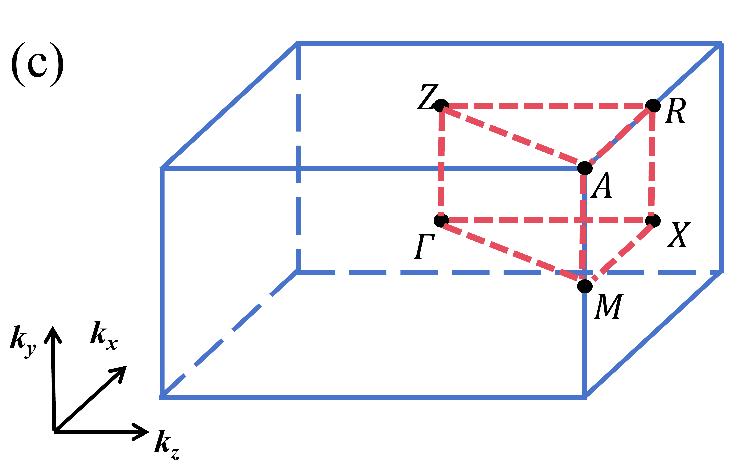}%
    \hfill
    \includegraphics[height=0.23\linewidth]{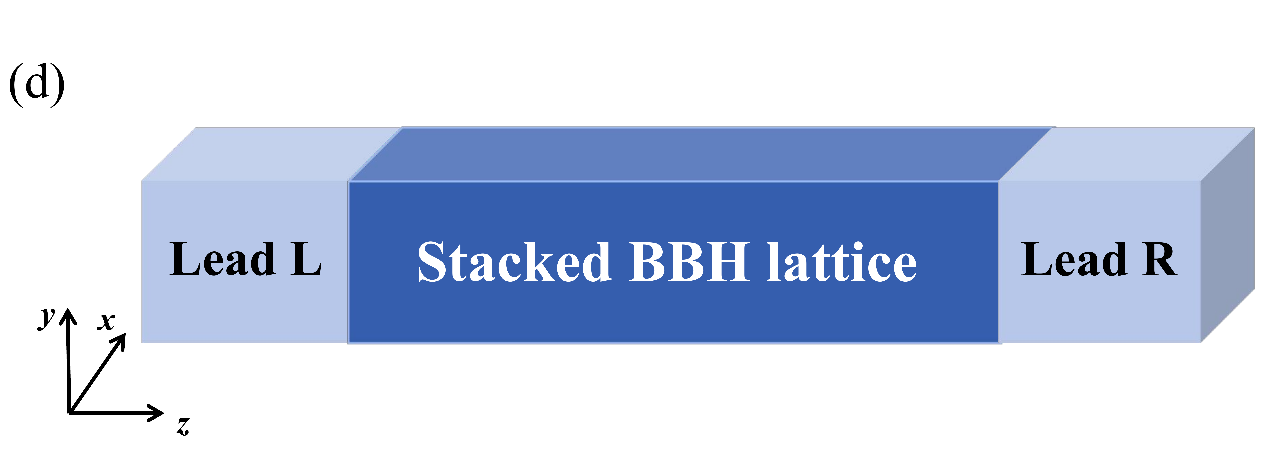}

    \caption{Lattice structure, bulk Brillouin zone, and transport geometry of the stacked BBH model. (a) Two-dimensional BBH quadrupole lattice with intracell hopping $t_1$ and intercell hopping $t_2$. (b) Three-dimensional lattice obtained by stacking BBH layers along $z$, with interlayer coupling $t_3$. (c) Bulk Brillouin zone with high-symmetry points labeled in the simple tetragonal convention \cite{Setyawan2010}; red dashed lines mark selected connections between them. (d) Two-terminal transport geometry along $z$: a central region of $L_x\times L_y\times L_z=20\times20\times100$ unit cells is connected to semi-infinite left ($L$) and right ($R$) leads of the same transverse cross section, with open boundary conditions along $x$ and $y$; colors distinguish the central region from the leads.}
    \label{fig1}
\end{figure}

As illustrated in Fig.\ref{fig1}(a), we start from the two-dimensional Benalcazar--Bernevig--Hughes (BBH) quadrupole model, which contains four orbitals per unit cell with intracell and intercell hopping amplitudes $t_1$ and $t_2$, respectively \cite{BBH2017Science,BBH2017PRB}. Stacking these layers along the $z$ direction and introducing orbital-dependent interlayer hopping yields the three-dimensional lattice shown in Fig.\ref{fig1}(b). Defining the four-component operator $\hat{\boldsymbol c}_{\mathbf R} =(\hat c_{\mathbf R,1},\ldots,\hat c_{\mathbf R,4})^T$, we write the real-space Hamiltonian as
\begin{equation}
\begin{aligned}
\hat H ={}&
\sum_{\mathbf R}
\hat{\boldsymbol c}_{\mathbf R}^{\dagger}
M\hat{\boldsymbol c}_{\mathbf R}\\
+&\sum_{\mathbf R,\mu=x,y,z}
\left(
\hat{\boldsymbol c}_{\mathbf R}^{\dagger}
T_\mu
\hat{\boldsymbol c}_{\mathbf R+\hat{\boldsymbol e}_\mu}
+\mathrm{H.c.}
\right),
\end{aligned}
\label{eq:real_space}
\end{equation}
where $\mathbf R$ labels the unit cell and $\hat{\boldsymbol e}_\mu$ denotes a unit-cell displacement along direction $\mu$. The matrix $M$ describes intracell hopping, while $T_\mu$ describes hopping between neighboring unit cells along direction $\mu$. These matrices are given by
\begin{equation}
\begin{aligned}
M &= t_1(\Gamma_2+\Gamma_4),\
T_x = \frac{t_2}{2}(\Gamma_4-i\Gamma_3),\qquad\\
T_y &= \frac{t_2}{2}(\Gamma_2-i\Gamma_1),\
T_z = \frac{t_3}{2}(\Gamma_2+\Gamma_4),
\end{aligned}
\label{eq:hopping_matrices}
\end{equation}
where $t_3$ controls the interlayer coupling. The Dirac matrices are defined as $\Gamma_{1/2/3}=-\tau_y\otimes\sigma_{x/y/z}$ and $\Gamma_4=\tau_x\otimes\sigma_0$. Here, $\tau_i$ and $\sigma_i$ are Pauli matrices acting on two internal orbital subspaces, and $\sigma_0$ is the identity matrix.

Under periodic boundary conditions, the Fourier transformation $\hat{\boldsymbol c}_{\mathbf R} =N^{-1/2}\sum_{\mathbf k} e^{i\mathbf k\cdot\mathbf R}\hat{\boldsymbol c}_{\mathbf k}$, with $N$ the number of unit cells, gives the Bloch Hamiltonian \cite{Lin2018}
\begin{equation}
\begin{aligned}
H(\mathbf k) ={}&
t_2\sin k_y\,\Gamma_1
+\left[t_{\mathrm{eff}}(k_z)
+t_2\cos k_y\right]\Gamma_2\\
&+t_2\sin k_x\,\Gamma_3
+\left[t_{\mathrm{eff}}(k_z)
+t_2\cos k_x\right]\Gamma_4,
\end{aligned}
\label{eq:bloch_hamiltonian}
\end{equation}
where
\begin{equation}
t_{\mathrm{eff}}(k_z)=t_1+t_3\cos k_z.
\label{eq:effective_hopping}
\end{equation}
The interlayer hopping thus produces the same momentum-dependent correction to the intracell couplings along both in-plane directions. We adopt the high-symmetry-point notation of the simple tetragonal Brillouin zone \cite{Setyawan2010}. In dimensionless momentum coordinates $(k_x,k_y,k_z)$, these points are $\Gamma=(0,0,0)$, $X=(0,\pi,0)$, $M=(\pi,\pi,0)$, $Z=(0,0,\pi)$, $R=(0,\pi,\pi)$, and $A=(\pi,\pi,\pi)$[Fig.~\ref{fig1}(c)]. Throughout this work, all lattice constants are set to unity, and $t_2=1$ is chosen as the energy unit. The Hamiltonian possesses chiral symmetry, $\Gamma_0H(\mathbf k)\Gamma_0^{-1}=-H(\mathbf k)$ with $\Gamma_0=\tau_z\otimes\sigma_0$.The Hamiltonian also preserves the in-plane mirror symmetries represented by $\mathcal{M}_x=\tau_x\otimes\sigma_z$ and $\mathcal{M}_y=\tau_x\otimes\sigma_x$, which reverse $k_x$ and $k_y$, respectively. These symmetries underlie the quantization of the Wannier-sector polarization used below.

For each fixed $k_z$, Eq.~\ref{eq:bloch_hamiltonian} describes an effective two-dimensional BBH model with intracell hopping $t_{\mathrm{eff}}(k_z)$. This dimensional-extension picture treats the three-dimensional system as a family of two-dimensional models parametrized by $k_z$ \cite{Lin2018}, providing a basis for analyzing the evolution of bulk nodes and higher-order boundary states under interlayer tuning.

\subsection{Higher-Order Topological Characterization and Hinge States}

For each fixed longitudinal momentum $k_z$, the Bloch Hamiltonian reduces to an isotropic two-dimensional BBH model with effective intracell hopping $t_{\mathrm{eff}}(k_z)$. The topology of the three-dimensional system can therefore be examined through its gapped two-dimensional momentum slices, following the dimensional-extension construction of quadrupolar semimetals \cite{Lin2018}.

We characterize these slices using the nested Wilson-loop construction of the BBH model \cite{BBH2017Science,BBH2017PRB}. The resulting Wannier-sector polarization provides the quadrupole-topology diagnostic used here, denoted by $q_{xy}(k_z)$. This construction is applied to gapped slices for which the relevant Wannier sector is spectrally isolated.

At half filling, the four-band Hamiltonian contains two occupied bands. For each fixed $k_z$, the Bloch eigenvalue equation is given by
\begin{equation}
   \begin{aligned}
     H(k_x,k_y;k_z)|u_n(\mathbf{k})\rangle
     =E_n(\mathbf{k})|u_n(\mathbf{k})\rangle,
     \quad n=1,2,
   \end{aligned}
   \label{eq:bloch_eigen}
\end{equation}
where $|u_n(\mathbf{k})\rangle$ denotes the cell-periodic Bloch eigenstate of the $n$-th occupied band. The two occupied eigenstates span the occupied-state subspace, which is represented by the matrix
\begin{equation}
   \begin{aligned}
     U(\mathbf{k})=
     \left(
     |u_1(\mathbf{k})\rangle,
     |u_2(\mathbf{k})\rangle
     \right).
   \end{aligned}
   \label{eq:occupied_subspace}
\end{equation}
This occupied-state basis is used to construct the Wilson-loop operators and the associated Wannier bands.

On a discretized momentum grid, the overlap matrix between neighboring momentum points along the $k_x$ direction is defined as
\begin{equation}
\begin{aligned}
M_x(\mathbf{k})=
U^\dagger(k_x+\Delta k_x,k_y;k_z)
U(k_x,k_y;k_z).
\end{aligned}
\label{eq:Mx}
\end{equation}

After extracting the unitary part $F_x(\mathbf{k})$ of the overlap matrix, the Wilson-loop operator along a closed loop in the $k_x$ direction is constructed as
\begin{equation}
\begin{aligned}
W_x(k_y,k_z)=
\prod_{k_x}
F_x(k_x,k_y;k_z).
\end{aligned}
\label{eq:Wx}
\end{equation}

Its eigenvalue equation is
\begin{equation}
\begin{aligned}
W_x(k_y,k_z)
\left|v_x^{j}\right\rangle
=
e^{i2\pi\nu_x^{j}}
\left|v_x^{j}\right\rangle ,
 \end{aligned}
\label{eq:wilson_eigen}
\end{equation}
where $\nu_x^{j}$ denotes the corresponding Wannier band.

When the Wannier spectrum is gapped and can be separated into distinct Wannier sectors, we select the $\nu_x^{-}$ sector and construct the associated Wannier-sector state as
\begin{equation}
\begin{aligned}
\left|w^{-}(k_y,k_z)\right\rangle=
U(k_x^{0},k_y;k_z)
\left|v_x^{-}(k_y,k_z)\right\rangle .
 \end{aligned}
\label{eq:wannier_state}
\end{equation}

A second Wilson loop is then evaluated along the $k_y$ direction within the selected Wannier sector,
\begin{equation}
\begin{aligned}
W_y^{(-)}(k_z)
=
\prod_{k_y}
\frac{
\left\langle
w^{-}(k_y+\Delta k_y,k_z)
\middle|
w^{-}(k_y,k_z)
\right\rangle
}{\left|\left\langle
w^{-}(k_y+\Delta k_y,k_z)
\middle|
w^{-}(k_y,k_z)
\right\rangle
\right|}.
\end{aligned}
\label{eq:Wy}
\end{equation}

For the isotropic BBH slices considered here, we use the nested Wannier-sector polarization as the momentum-resolved quadrupole invariant,
\begin{equation}
\begin{aligned}
q_{xy}(k_z)
=
-\frac{1}{2\pi}
\arg W_y^{(-)}(k_z)
\qquad
(\mathrm{mod}\ 1).
\end{aligned}
\label{eq:qxy}
\end{equation}

When the protecting symmetries of the BBH model are preserved and both the slice energy gap and the Wannier-sector gap required by the nested construction remain open, $q_{xy}(k_z)$ is quantized to $0$ or $1/2$ modulo unity \cite{BBH2017Science,BBH2017PRB}. For the present isotropic model, $q_{xy}=1/2$ identifies a quadrupole-topological slice, whereas $q_{xy}=0$ identifies a trivial slice.

To examine the boundary manifestation of the slice topology, we consider a rod geometry with open boundaries along $x$ and $y$ and periodic boundaries along $z$. For the BBH boundary termination used here, nontrivial two-dimensional slices support corner-localized states. As $k_z$ varies, these states form branches localized along the longitudinal hinges \cite{Lin2018,Wieder2020}. We therefore compare the rod spectrum with $q_{xy}(k_z)$ at identical model parameters.The longitudinal momentum $k_z$ remains a good quantum number in this geometry. For a transverse cross section containing $L_x\times L_y$ unit cells, the rod Hamiltonian is constructed using the effective intracell block
\begin{equation}
M_{\mathrm{eff}}(k_z)
=
[t_1+t_3\cos k_z](\Gamma_2+\Gamma_4),
\label{eq:rod_intracell}
\end{equation}
together with the transverse hopping matrices $T_x$ and $T_y$. Hoppings across the transverse boundaries are omitted. The resulting single-particle Hamiltonian $H_{\mathrm{rod}}(k_z)$ is a $4L_xL_y\times4L_xL_y$ matrix, and its eigenstates satisfy
\begin{equation}
H_{\mathrm{rod}}(k_z)|\psi_n(k_z)\rangle
=
E_n(k_z)|\psi_n(k_z)\rangle.
\label{eq:rod_spectrum}
\end{equation}
Diagonalizing $H_{\mathrm{rod}}(k_z)$ over $k_z\in[-\pi,\pi]$ yields the rod spectrum $E_n(k_z)$.

The rod spectrum contains both boundary-localized and extended states. To distinguish hinge states from other low-energy states, we examine their transverse probability distributions. Localization near the corners of the cross section identifies the corresponding states as hinge-localized. For an eigenstate $|\psi_n(k_z)\rangle$, the probability density on unit cell $(x,y)$ is
\begin{equation}
\rho_n(x,y;k_z)
=
\sum_{\alpha=1}^{4}
|\psi_{n,\alpha}(x,y;k_z)|^2,
\label{eq:state_density}
\end{equation}
where $\alpha$ labels the four orbitals within each unit cell.

For degenerate or nearly degenerate low-energy states, we characterize their spatial distribution using the summed probability density of a selected subspace $\mathcal S$. The normalized distribution is
\begin{equation}
P_{\mathcal S}(x,y;k_z)
=
\frac{
\displaystyle\sum_{n\in\mathcal S}\rho_n(x,y;k_z)
}{
\displaystyle\sum_{x',y'}\sum_{n\in\mathcal S}
\rho_n(x',y';k_z)
}.
\label{eq:subspace_density}
\end{equation}
The near-zero-energy subspace is selected using $|E_n(k_z)|<E_c$, where $E_c$ is a small energy cutoff. If no state satisfies this criterion, the four states with the smallest $|E_n|$ are used to visualize the low-energy spatial distribution, without assuming that they are hinge states. Summation over the selected subspace makes $P_{\mathcal S}$ invariant under unitary changes of basis within that subspace.

\subsection{Two-Terminal Conductance}
\label{2C}
We consider the two-terminal geometry illustrated in Fig.~\ref{fig1}(d), where a finite central region is connected to left ($L$) and right ($R$) semi-infinite leads along the $z$ direction. The central region contains $L_x\times L_y\times L_z=20\times20\times100$ unit cells. Open boundary conditions are imposed along $x$ and $y$, and the leads have the same transverse cross section as the central region. We evaluate the zero-temperature linear-response conductance within the noninteracting, phase-coherent nonequilibrium Green's function framework~\cite{Wimmer2009,Jauho1994}.

The semi-infinite leads are incorporated through their retarded self-energies,
\begin{equation}
    \Sigma_\alpha^r(E)
    = V_{C\alpha} g_\alpha^r(E) V_{\alpha C},
    \qquad \alpha=L,R,
    \label{eq:lead_self_energy}
\end{equation}
where $g_\alpha^r(E)$ is the surface Green's function of the isolated lead $\alpha$. The matrix $V_{C\alpha}$ couples its surface degrees of freedom to the central region, with $V_{\alpha C}=V_{C\alpha}^{\dagger}$. The retarded Green's function of the central region is
\begin{equation}
    G_C^r(E)=
    \left[
        (E+i\eta)\mathbb{I}
        -H_C-\Sigma_L^r(E)-\Sigma_R^r(E)
    \right]^{-1},
    \label{eq:central_retarded_green}
\end{equation}
where $H_C$ is the central-region Hamiltonian and $\eta\to0^{+}$ specifies the retarded boundary condition. The advanced Green's function satisfies $G_C^a(E)=[G_C^r(E)]^\dagger$. Coupling to lead $\alpha$ produces the level-broadening matrix
\begin{equation}
    \Gamma_\alpha(E)
    =i\left[\Sigma_\alpha^r(E)-\Sigma_\alpha^a(E)\right],
    \qquad
    \Sigma_\alpha^a(E)=[\Sigma_\alpha^r(E)]^\dagger.
    \label{eq:lead_broadening}
\end{equation}

For the present noninteracting system, the total transmission is given by \cite{Wimmer2009}
\begin{equation}
    T(E)=
    \operatorname{Tr}\left[
        \Gamma_L(E)G_C^r(E)
        \Gamma_R(E)G_C^a(E)
    \right],
    \label{eq:transmission}
\end{equation}
where the trace includes all spatial and orbital degrees of freedom in the central region. In the steady-state limit, the current takes the Landauer form
\cite{Wimmer2009,Jauho1994},
\begin{equation}
    I=\frac{e}{h}\int dE\,
    T(E)\left[f_L(E)-f_R(E)\right],
    \label{eq:landauer_current}
\end{equation}
where $e>0$ and $f_\alpha(E)= [\exp((E-\mu_\alpha)/(k_{\mathrm B}T_{\mathrm{el}}))+1]^{-1}$ is the Fermi distribution of lead $\alpha$. Here, $\mu_\alpha$ is its electrochemical potential and $T_{\mathrm{el}}$ is the common reservoir temperature.

Defining the bias by $\mu_L-\mu_R=eV$, the zero-temperature linear-response conductance is
\begin{equation}
    G(E_F)
    =\left.\frac{\partial I}{\partial V}\right|_{V=0}
    =\frac{e^2}{h}T(E_F),
    \label{eq:two_terminal_conductance}
\end{equation}
with the transmission evaluated at equilibrium. The four internal degrees of freedom represent orbitals, so no additional spin-degeneracy factor is included. All conductances are reported in units of $e^2/h$. The lead surface Green's functions and the resulting self-energies are evaluated numerically to obtain $T(E)$ and $G(E_F)$.

    \section{Numerical Results and Discussion}
    \subsection{Bulk gap closing and nodal structure}
\label{subsec:bulk_nodes}
\begin{figure}[!t]
    \centering
    \includegraphics[width=0.85\columnwidth]{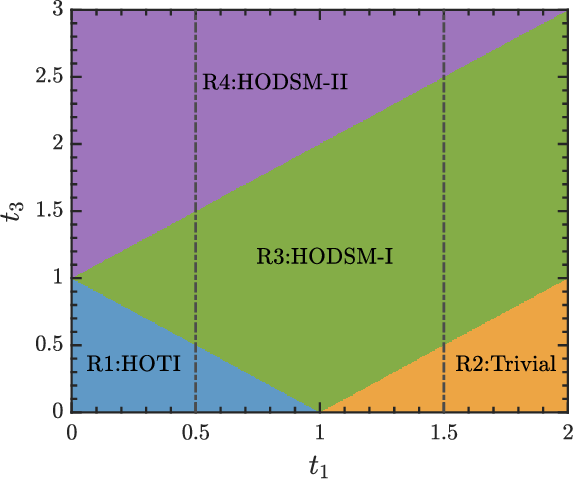}
    \caption{Partition of the $(t_1,t_3)$ parameter plane into four regions, $R_1$--$R_4$ for $t_2=1$. The boundaries between the colored regions are determined by the bulk gap-closing conditions $t_3=|1-t_1|$ and $t_3=1+t_1$. The vertical dashed lines indicate the two representative paths at fixed $t_1=0.5$ and $t_1=1.5$, along which $t_3$ is varied. The topological character of the four regions is identified in the subsequent analysis.}
    \label{fig:phase_diagram}
\end{figure}

We first determine the bulk gap-closing conditions for $t_1\geq 0$ and $t_3\geq 0$, with $t_2=1$. Using the anticommutation relations$\{\Gamma_i,\Gamma_j\}=2\delta_{ij}I_4$, the Bloch Hamiltonian yields two doubly degenerate energy branches,
\begin{equation}
\begin{aligned}
E_{\pm}(\mathbf{k})
= \pm \sqrt{
\begin{aligned}
&\sin^2 k_x+\left[t_{\mathrm{eff}}(k_z)+\cos k_x\right]^2+\\
&\sin^2 k_y+\left[t_{\mathrm{eff}}(k_z)+\cos k_y\right]^2 \\
\end{aligned}
}.\end{aligned}
\label{eq:bulk_spectrum}
\end{equation}

The condition $E_{\pm}(\mathbf{k})=0$ requires $(k_x,k_y)=(\pi,\pi)$ with $t_{\mathrm{eff}}=1$, or $(k_x,k_y)=(0,0)$ with $t_{\mathrm{eff}}=-1$. Thus, bulk nodes can occur only on the $M$--$A$ and $\Gamma$--$Z$ lines.

Along the $M$--$A$ line, $k_x=k_y=\pi$, so that $\cos k_x=\cos k_y=-1$ and the gap-closing condition reduces to $t_{\mathrm{eff}}(k_z)=1$. For $t_3>0$, this gives $\cos k_z=(1-t_1)/t_3$. The constraint $|\cos k_z|\leq1$ then requires $t_3\geq|1-t_1|$, with equality defining the corresponding boundary. Similarly, along the $\Gamma$--$Z$ line, $k_x=k_y=0$, and the gap closes when $t_{\mathrm{eff}}(k_z)=-1$. Thus, $\cos k_z=-(1+t_1)/t_3$, which requires $t_3\geq1+t_1$. The two boundaries are therefore
\begin{equation}
t_{3,c1}=|1-t_1|,
\qquad
t_{3,c2}=1+t_1.
\label{eq:phase_boundaries}
\end{equation}

\begin{figure*}[t] 
    \centering 
    \resizebox{\textwidth}{!}{
        \begin{tabular}{@{}c@{\hspace{3mm}}c@{}} 
            \includegraphics[height=5cm]{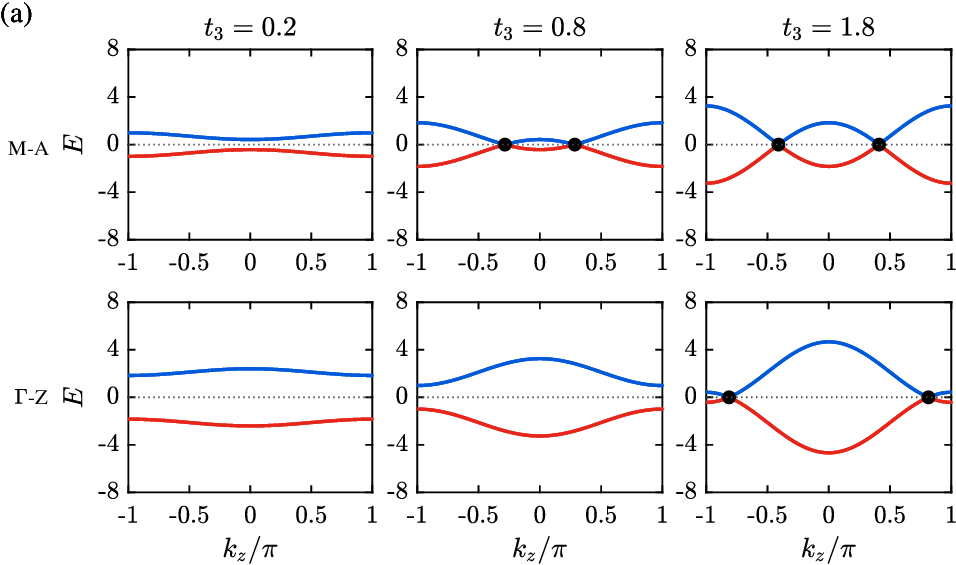} 
            &
            \includegraphics[height=5cm]{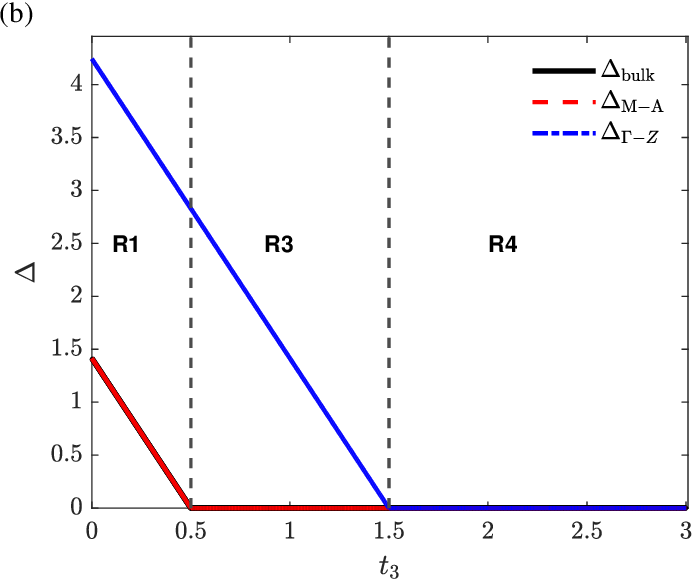} 
            \\[4mm] 
            \includegraphics[height=5cm]{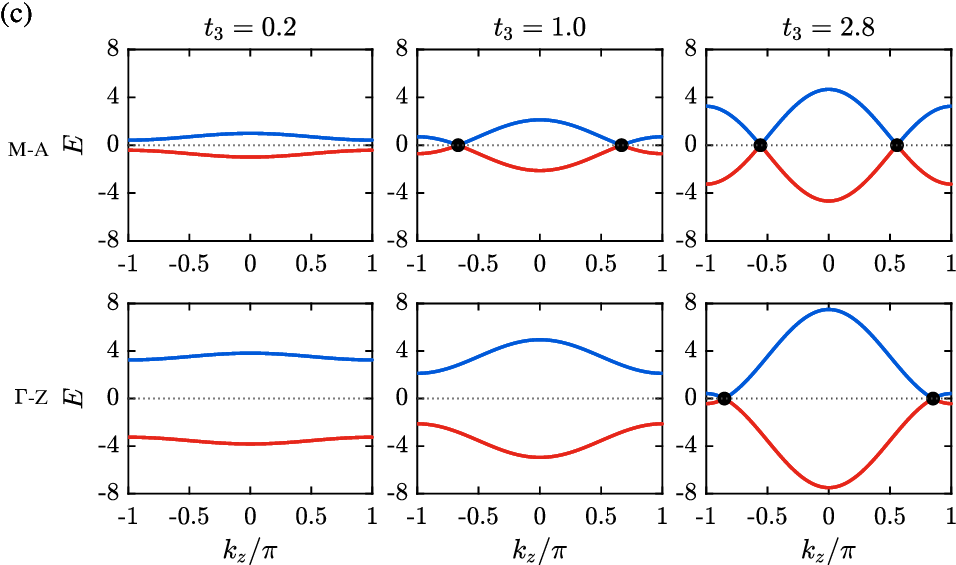} 
            &
            \includegraphics[height=5cm]{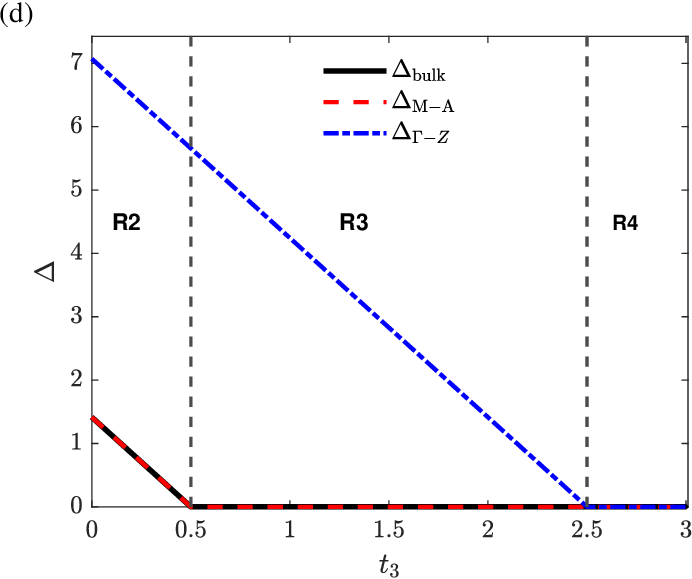} 
        \end{tabular}
    } 
    \caption{
        Bulk spectra and gap evolution along the $t_1=0.5$ and $t_1=1.5$ parameter paths. (a) Bulk spectra for $t_1=0.5$ at $t_3=0.2$, $0.8$, and $1.8$, from left to right. The upper and lower rows show spectra at fixed $(k_x,k_y)=(\pi,\pi)$ and $(0,0)$, respectively, with $k_z$ spanning $[-\pi,\pi]$. These cuts contain the $M$--$A$ and $\Gamma$--$Z$ segments together with their extensions to negative $k_z$. Black dots mark band-touching points, and horizontal dotted lines indicate zero energy. (b) Minimum gaps as functions of $t_3$ for $t_1=0.5$: the global bulk gap $\Delta_{\mathrm{bulk}}$ (black solid), $\Delta_{M\text{--}A}$ (red dashed), and $\Delta_{\Gamma\text{--}Z}$ (blue dash-dotted). Vertical dashed lines at $t_3=0.5$ and $1.5$ separate $R_1$, $R_3$, and $R_4$. (c) Bulk spectra for $t_1=1.5$ at $t_3=0.2$, $1.0$, and $2.8$, in the same format as (a). (d) Corresponding gap evolution, with boundaries at $t_3=0.5$ and $2.5$ separating $R_2$, $R_3$, and $R_4$. Energies, gaps, and hopping amplitudes are expressed in units of $t_2$.}
    \label{fig:bulk_band_gap} 
\end{figure*}

The two boundaries partition the parameter plane into four regions, labeled $R_1$--$R_4$ in Fig.~\ref{fig:phase_diagram}. To resolve the bulk spectral evolution across these regions, we consider two representative paths at fixed $t_1=0.5$ and $t_1=1.5$, along which the interlayer coupling $t_3$ is increased. The first path traverses $R_1$, $R_3$, and $R_4$, whereas the second traverses $R_2$, $R_3$, and $R_4$. We select $t_3=0.2$, $0.8$, and $1.8$ for the former and $t_3=0.2$, $1.0$, and $2.8$ for the latter. The corresponding bulk spectra and gap evolution are shown in Fig.~\ref{fig:bulk_band_gap}.

Along the $t_1=0.5$ path, the bulk spectrum evolves from a fully gapped state to regimes containing one and two pairs of Dirac nodes [Fig.~\ref{fig:bulk_band_gap}(a)]. At $t_3=0.2$, the system lies in $R_1$ and remains gapped. The gap first closes at $t_3=0.5$ at $(k_x,k_y,k_z)=(\pi,\pi,0)$. Beyond this threshold, the band touching separates into a pair of nodes on $M$--$A$, as illustrated by $t_3=0.8$ in $R_3$. A further gap closing occurs at $t_z=1.5$ at $(0,0,\pi)$, giving rise to an additional pair on $\Gamma$--$Z$. The spectrum at $t_3=1.8$ therefore exhibits two coexisting node pairs, characteristic of $R_4$.

The $t_1=1.5$ path reaches the same nodal regimes from the other gapped region, $R_2$ [Fig.~\ref{fig:bulk_band_gap}(c)]. Here, the first gap closing also occurs at $t_3=0.5$, but at $(\pi,\pi,\pi)$ rather than $(\pi,\pi,0)$. The spectrum at $t_3=1.0$ contains one node pair on $M$--$A$. The second threshold is shifted to $t_3=2.5$, beyond which an additional pair appears on $\Gamma$--$Z$, as seen at $t_3=2.8$. Thus, the two paths connect different gapped regions to the same sequence of one-pair and two-pair nodal regimes.

The gap evolution provides a complementary signature of these transitions [Figs.~\ref{fig:bulk_band_gap}(b) and \ref{fig:bulk_band_gap}(d)].Here, the gap is defined as the minimum conduction--valence band separation over the full Brillouin zone or the specified momentum line. Along both paths, the global bulk gap $\Delta_{\mathrm{bulk}}$ and the minimum gap on $M$--$A$ vanish at the first threshold, while the minimum gap on $\Gamma$--$Z$ remains finite until the second threshold. Importantly, $\Delta_{\mathrm{bulk}}$ remains zero across the $R_3$--$R_4$ boundary. This boundary therefore marks the emergence of an additional node pair, rather than a reopening of the global bulk gap.

These results establish the bulk spectral distinction between the four regions: $R_1$ and $R_2$ are gapped, whereas $R_3$ and $R_4$ contain one and two node pairs, respectively. To determine their topological character, we next examine the momentum-resolved quadrupole invariant together with the rod spectra and the spatial localization of the associated boundary states.

\subsection{Quadrupole topology and hinge-state correspondence}
\label{3B}
\begin{figure*}[p]
    \centering
    \includegraphics[width=0.32\textwidth]
    {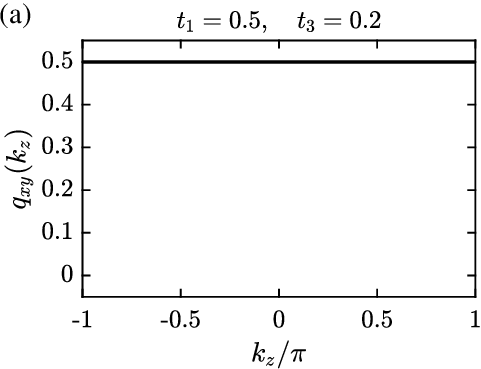}\hfill
    \includegraphics[width=0.32\textwidth]
    {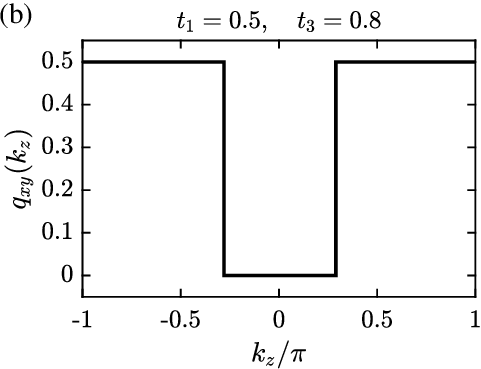}\hfill
    \includegraphics[width=0.32\textwidth]
    {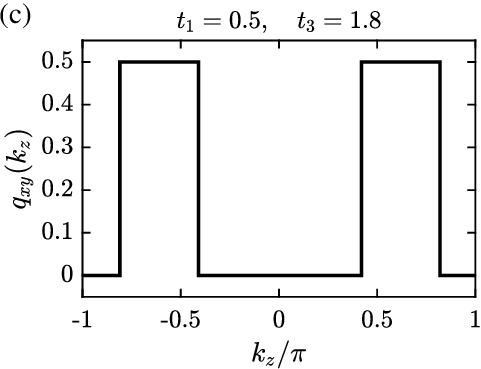}

    \par\vspace{0.3cm}

    \includegraphics[width=0.32\textwidth]
    {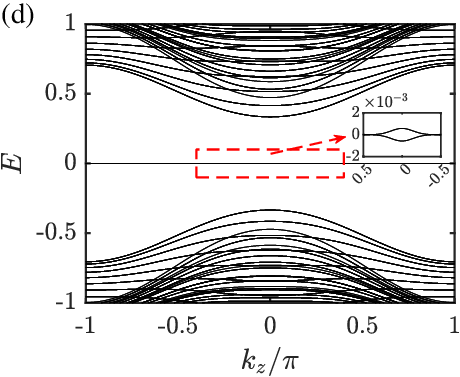}\hfill
    \includegraphics[width=0.32\textwidth]
    {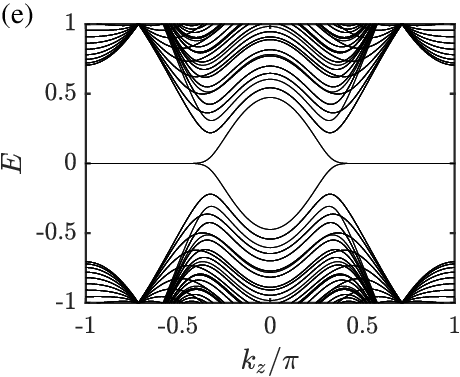}\hfill
    \includegraphics[width=0.32\textwidth]
    {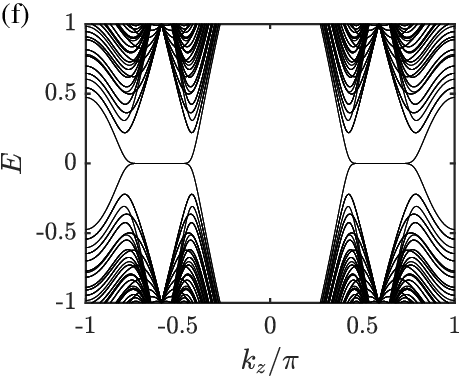}

    \caption{Momentum-resolved quadrupole invariant and rod spectra along the $t_1=0.5$ path. (a)--(c) $q_{xy}(k_z)$ for $t_3=0.2$, $0.8$, and $1.8$, respectively. (d)--(f) Corresponding rod spectra at the same parameters as the panels directly above. The rod has a transverse cross section of $L_x=L_y=20$ unit cells, with open boundaries along $x$ and $y$ and periodic boundaries along $z$. The inset in (d) provides an enlarged view of the
near-zero-energy branches, resolving their small splitting and dispersion.Energy is expressed in units of $t_2$.}
    \label{fig:topology_gamma0.5}

    \vspace{4mm}
    \includegraphics[width=0.325\textwidth]
    {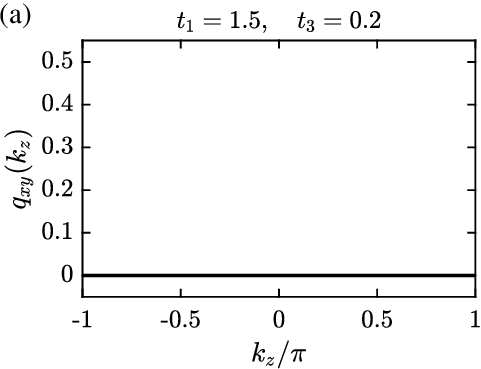}
    \hfill
    \includegraphics[width=0.325\textwidth]
    {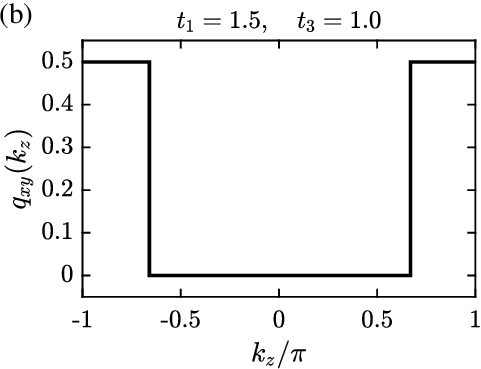}
    \hfill
    \includegraphics[width=0.325\textwidth]
    {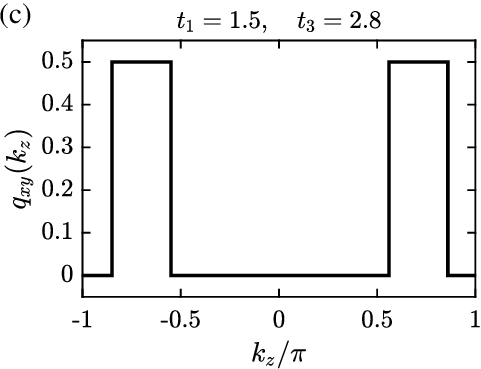}

    \vspace{2mm}
    \includegraphics[width=0.325\textwidth]
    {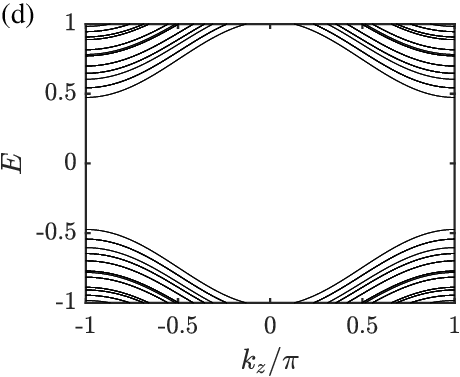}
    \hfill
    \includegraphics[width=0.325\textwidth]
    {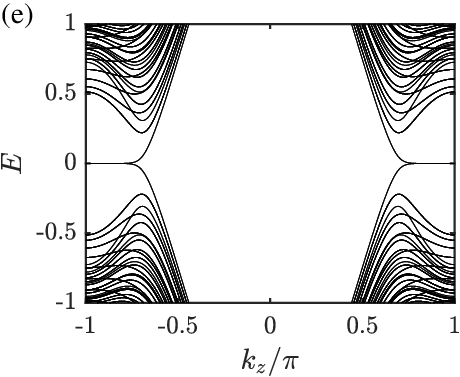}
    \hfill
    \includegraphics[width=0.325\textwidth]
    {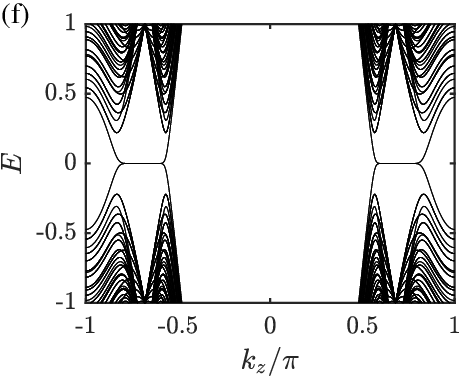}

    \caption{Momentum-resolved quadrupole invariant and rod spectra along the $t_1=1.5$ path. (a)--(c) $q_{xy}(k_z)$ for $t_3=0.2$, $1.0$, and $2.8$, respectively. (d)--(f) Corresponding rod spectra for a transverse cross section of $L_x=L_y=20$ unit cells, with open boundaries along $x$ and $y$ and periodic boundaries along $z$. Each column compares the slice topology and boundary spectrum at identical parameters. The quadrupole invariant is undefined at the bulk gap-closing momenta. Energy is expressed in units of $t_2$.}
     \label{fig:topology_gamma1.5}
\end{figure*}

\begin{figure*}[!t]
    \centering
    \setlength{\unitlength}{0.001\textwidth}
    \begin{picture}(1000,520)
        \put(  1,291){\includegraphics[width=0.303\textwidth]{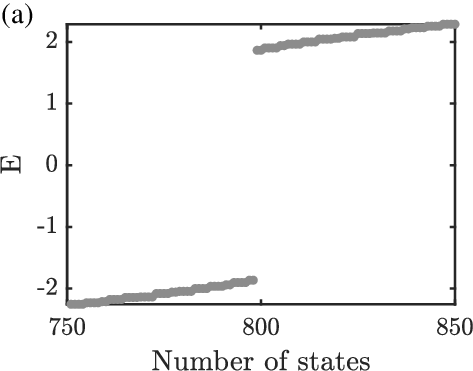}}
        \put(325,291){\includegraphics[width=0.303\textwidth]{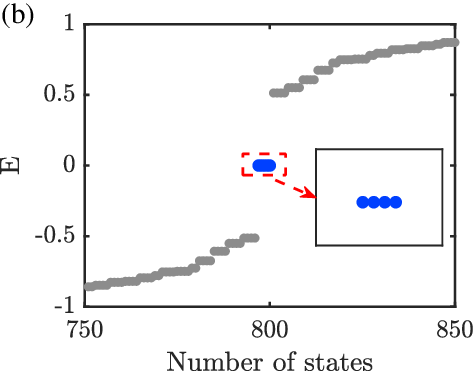}}
        \put(654,291){\includegraphics[width=0.303\textwidth]{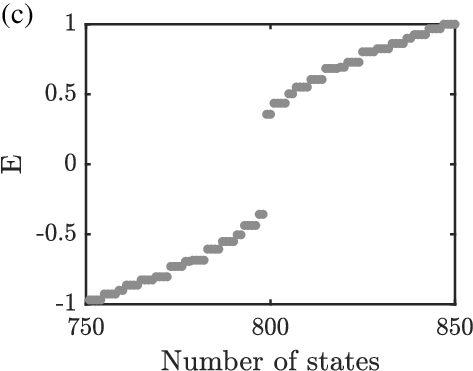}}
        
        \put(4,3){\includegraphics[trim=0 0 12bp 0,clip,width=0.3\textwidth]
        {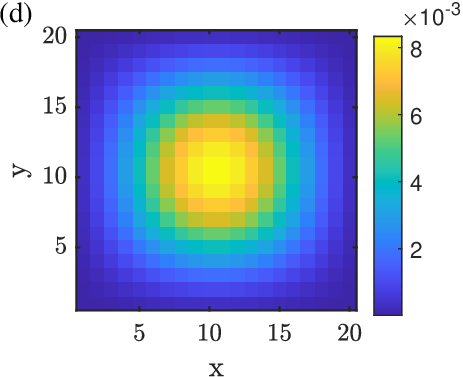}}
        \put(332,3){\includegraphics[trim=0 0 12bp 0,clip,width=0.3\textwidth]{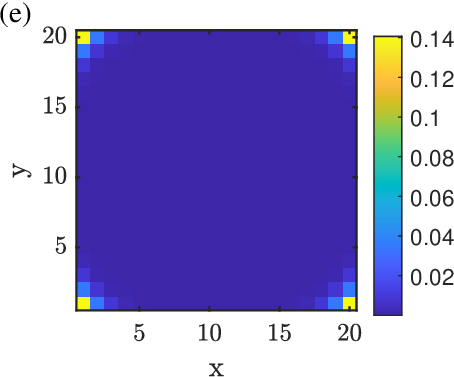}}
        \put(661,3){\includegraphics[trim=0 0 12bp 0,clip,width=0.3\textwidth]{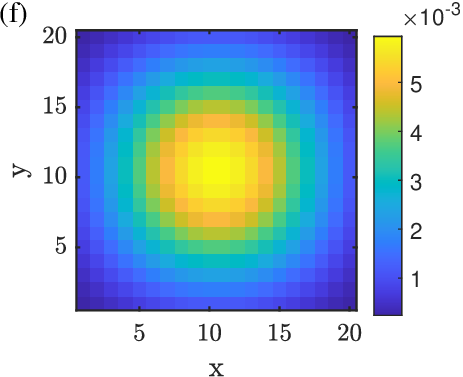}}
       \end{picture}
    \caption{Slice-resolved energy levels and transverse probability densities at $t_1=0.5$, $t_3=1.8$, and $t_2=1$. (a)--(c) Energy levels closest to zero for $k_z=0$, $0.5\pi$, and $0.9\pi$, respectively, corresponding to $q_{xy}=0$, $1/2$, and $0$. States satisfying $|E_n|<10^{-5}t_2$ are highlighted in blue, and their summed probability density is used to construct the corresponding spatial distribution. For the nontrivial slice in (b), these states yield the probability-density map in (e). Since no state in (a) or (c) satisfies this criterion, the four states with the smallest $|E_n|$ are selected in each case to calculate the probability-density maps in (d) and (f), respectively. The nontrivial slice exhibits four-corner localization, whereas the selected states of the two trivial slices have predominantly interior weight. Each probability-density map is normalized to unit total weight, and the color scales differ between panels. Energies are expressed in units of $t_2$.}
    \label{fig:hinge_localization}
\end{figure*}

To identify the topological character of $R_1$--$R_4$, we first examine the momentum-resolved quadrupole invariant and then compare it with the rod spectrum. For the isotropic BBH slices with $t_2=1$, the gapped slices satisfy \cite{BBH2017Science,BBH2017PRB,Lin2018}
\begin{equation}
q_{xy}(k_z)=
\begin{cases}
\dfrac{1}{2}, & |t_{\mathrm{eff}}(k_z)|<1,\\[4pt]
0, & |t_{\mathrm{eff}}(k_z)|>1.
\end{cases}
\label{eq:slice_topology}
\end{equation}
The effective hopping $t_{\mathrm{eff}}(k_z)$ therefore determines which momentum slices are quadrupole-topological. At $t_{\mathrm{eff}}=\pm1$, the slice gap closes and the insulating-slice invariant is undefined.

Figs.~\ref{fig:topology_gamma0.5} and \ref{fig:topology_gamma1.5} display $q_{xy}(k_z)$ above the corresponding rod spectra for the two parameter paths. The quadrupole invariant is evaluated for periodic two-dimensional slices, whereas the rod spectra use a transverse cross section of $L_x=L_y=20$ unit cells with open boundaries along $x$ and $y$. Periodicity along $z$ is retained in both calculations. For the BBH termination used here, corner states of nontrivial slices form longitudinal hinge branches as $k_z$ varies \cite{Lin2018,Wieder2020}. Their momentum extent can thus be compared directly with the intervals in which $q_{xy}=1/2$.

The distinction between the two gapped regions is already apparent at $t_3=0.2$. For $t_1=0.5$ in $R_1$, $q_{xy}=1/2$ throughout the Brillouin zone [Fig.~\ref{fig:topology_gamma0.5}(a)]. The corresponding rod spectrum contains near-zero-energy branches across the full $k_z$ range, separated from the higher-energy states [Fig.~\ref{fig:topology_gamma0.5}(d)]. The enlarged low-energy spectrum resolves a small splitting and dispersion, consistent with hybridization between corner states in a finite cross section. For $t_1=1.5$ in $R_2$, $q_{xy}$ instead vanishes for all $k_z$, and the rod spectrum retains a gap around zero energy without the corresponding in-gap branches [Figs.~\ref{fig:topology_gamma1.5}(a,d)]. Thus, the two bulk-gapped regions exhibit distinct slice topology and boundary spectra.

In $R_3$, the nontrivial slices occupy
\begin{equation}
k_M<|k_z|\leq\pi,
\qquad
k_M=\arccos\left(\frac{1-t_1}{t_3}\right).
\label{eq:r3_interval}
\end{equation}
For $(t_1,t_3)=(0.5,0.8)$, the quadrupole invariant drops to zero around $k_z=0$ while remaining $1/2$ near the zone boundary [Fig.~\ref{fig:topology_gamma0.5}(b)]. The rod spectrum exhibits the same momentum selection: the near-zero-energy branches persist in the outer intervals, whereas the central interval lacks these branches and develops a gap around zero energy [Fig.~\ref{fig:topology_gamma0.5}(e)]. For $(t_1,t_3)=(1.5,1.0)$, nontrivial slices and the associated low-energy branches instead emerge from the initially trivial configuration [Figs.~\ref{fig:topology_gamma1.5}(b,e)]. In both cases, the boundary branches extend across the periodic zone boundary, joining the node projections through the nontrivial slice interval.

The second node pair in $R_4$ introduces an additional boundary to the nontrivial slice intervals. The quadrupole invariant is now nonzero only for
\begin{equation}
k_M<|k_z|<k_\Gamma,
\qquad
k_\Gamma=
\arccos\left(-\frac{1+t_1}{t_3}\right).
\label{eq:r4_intervals}
\end{equation}
Accordingly, the rod spectra at $(t_1,t_3)=(0.5,1.8)$ and $(1.5,2.8)$ contain two separated sets of near-zero-energy segments [Figs.~\ref{fig:topology_gamma0.5}(f) and \ref{fig:topology_gamma1.5}(f)]. These segments occupy the same intervals as the $q_{xy}=1/2$ plateaus, while both the central and zone-boundary intervals lack the corresponding near-zero-energy branches. Each nontrivial interval is bounded by projections of nodes on $M$--$A$ and $\Gamma$--$Z$. The evolution from $R_3$ to $R_4$ therefore reorganizes the connectivity and momentum extent of the boundary spectrum without changing the value $q_{xy}=1/2$ within each nontrivial slice.

The analytic node projections specify the boundaries of the nontrivial intervals in the bulk limit. In a finite rod, transverse confinement and hybridization can modify the detailed spectrum near these boundaries, so the correspondence concerns the momentum support of the boundary branches rather than an exact zero-energy crossing at every projected node. Moreover, low energy alone does not establish hinge localization. We therefore examine the transverse probability density using the same boundary termination throughout, since higher-order boundary signatures can depend on the termination \cite{Khalaf2021Boundary}.

\begin{figure*}[!t]
    \centering
    \includegraphics[width=0.325\textwidth]
    {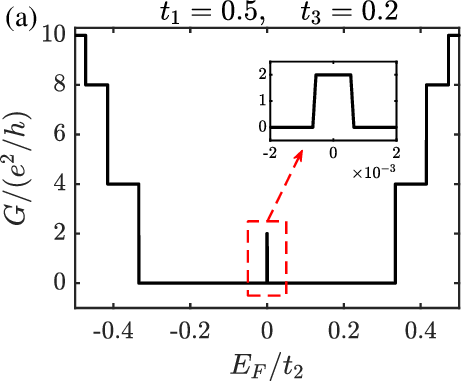}
    \hfill
    \includegraphics[width=0.325\textwidth]
    {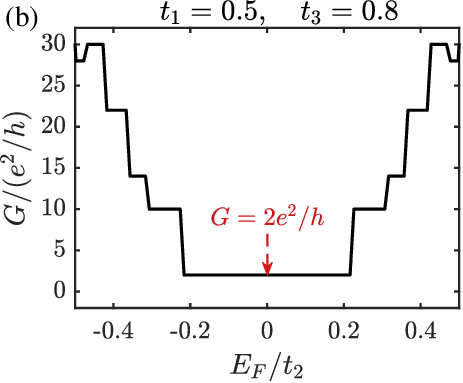}
    \hfill
    \includegraphics[width=0.325\textwidth]
    {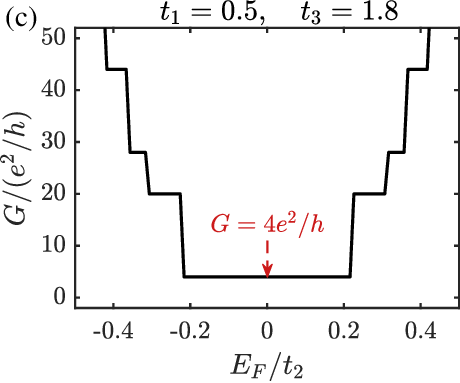}

    \vspace{2mm}
    \includegraphics[width=0.325\textwidth]
    {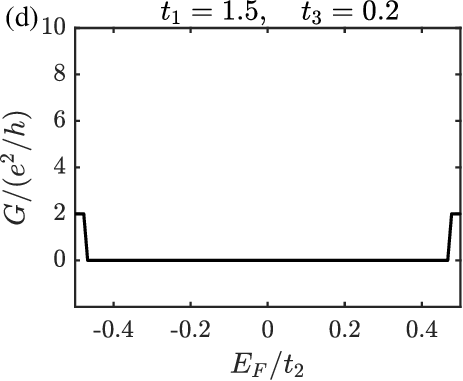}
    \hfill
    \includegraphics[width=0.325\textwidth]
    {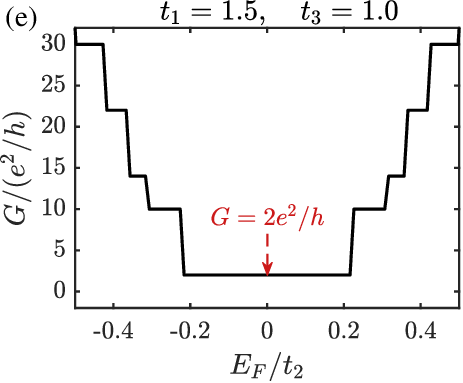}
    \hfill
    \includegraphics[width=0.325\textwidth]
    {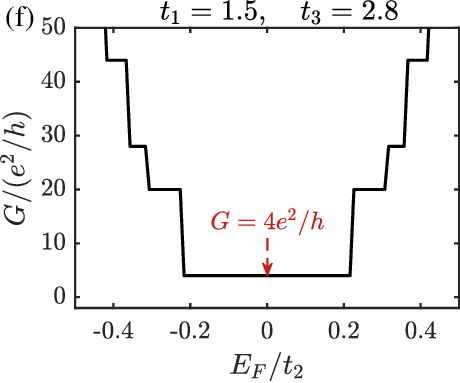}

    \caption{Longitudinal two-terminal conductance $G$ as a function of the Fermi energy $E_F$ for a central sample of $L_x\times L_y\times L_z=20\times20\times100$ unit cells. (a)--(c) $t_1=0.5$, with $t_3=0.2$, $0.8$, and $1.8$, respectively. (d)--(f) $t_1=1.5$, with $t_3=0.2$, $1.0$, and $2.8$, respectively. Open boundary conditions are imposed along $x$ and $y$, and semi-infinite leads are attached along $z$. Panels (b),(e) and (c),(f) correspond to semimetallic regimes with one and two pairs of bulk Dirac nodes, respectively, exhibiting low-energy plateaus near $2e^2/h$ and $4e^2/h$. The inset in (a) enlarges the narrow conducting window near zero energy, resolved using an energy step of $\delta E_F=10^{-4}t_2$. Energies and conductances are expressed in units of $t_2$ and $e^2/h$, respectively.}
    \label{fig:conductance}
\end{figure*}
To resolve the spatial character of the low-energy branches, we compare three momentum slices at fixed $t_1=0.5$ and $t_3=1.8$, using the same $L_x=L_y=20$ cross section and boundary termination [see Fig.~\ref{fig:hinge_localization}]. At $k_z=0.5\pi$, the effective hopping is $t_{\mathrm{eff}}=0.5$, placing the slice in the $q_{xy}=1/2$ regime. The discrete spectrum contains a near-zero-energy manifold separated from the remaining levels, and its summed probability density is concentrated at the four corners [Figs.~\ref{fig:hinge_localization}(b,e)]. This spatial localization identifies the states as the corner modes underlying the longitudinal hinge branches.

The slices at $k_z=0$ and $0.9\pi$ provide comparisons on opposite sides of the nontrivial momentum interval. Their effective hoppings are $2.3$ and approximately $-1.212$, respectively, and both have $q_{xy}=0$. In each case, the spectrum is gapped around zero energy, while the selected low-energy states have predominantly interior weight rather than four-corner localization [Figs.~\ref{fig:hinge_localization}(a,d) and \ref{fig:hinge_localization}(c,f)]. Together with the momentum-resolved rod spectra, these results connect the nontrivial quadrupole intervals to near-zero-energy branches with corner-localized transverse profiles, establishing their hinge character for the termination studied.

Combining the bulk nodal structure, quadrupole invariant, and boundary-state analysis identifies the four regions in Fig.~\ref{fig:phase_diagram}. Region $R_1$ is a stacked higher-order topological insulator (HOTI), with a gapped bulk and nontrivial quadrupole slices throughout the Brillouin zone, whereas $R_2$ is a trivial insulator. Regions $R_3$ and $R_4$ are higher-order Dirac semimetals supporting hinge branches over their nontrivial slice intervals. We denote these regimes HODSM-I and HODSM-II, according to whether the bulk contains one or two pairs of Dirac nodes, respectively. Their distinction is reflected in the different momentum connectivity of the hinge branches.

\subsection{Longitudinal two-terminal conductance}

We next examine how the evolution of the bulk nodal structure and hinge-state spectrum manifests itself in longitudinal transport. Using the method described in Sec.~\ref{2C}, we calculate the zero-temperature two-terminal conductance of a central sample containing $L_x\times L_y\times L_z=20\times20\times100$ unit cells. Fig.~\ref{fig:conductance} shows the conductance as a function of the Fermi energy for the two representative parameter paths, with $t_1=0.5$ in the upper row and $t_1=1.5$ in the lower row.

The main transport signature is the doubling of the low-energy conductance plateau between the two semimetallic regimes. For $(t_1,t_3)=(0.5,0.8)$ and $(1.5,1.0)$, the bulk spectrum contains one pair of Dirac nodes, and the conductance exhibits a plateau at approximately $2e^2/h$ [Figs.~\ref{fig:conductance}(b) and \ref{fig:conductance}(e)]. For $(t_1,t_3)=(0.5,1.8)$ and $(1.5,2.8)$, a second pair of bulk Dirac nodes is present, and the corresponding low-energy plateau reaches approximately $4e^2/h$ [Figs.~\ref{fig:conductance}(c) and \ref{fig:conductance}(f)]. The same correspondence is therefore observed along paths originating from either the higher-order topological or the trivial insulating region.

This plateau sequence can be understood in terms of the available transmission channels. In the Landauer description, $G(E_F)=(e^2/h)\sum_n T_n(E_F)$, where $T_n$ denotes a transmission eigenvalue \cite{Fisher1981,Khomyakov2005}. In the ideal ballistic limit with perfectly matched leads, the plateau values $2e^2/h$ and $4e^2/h$ correspond to two and four fully transmitted channels, respectively. The appearance of the additional node pair is thus accompanied, for the parameter sets studied here, by an increased low-energy transmission. This relates the change in nodal structure to the transport response, while the plateau height itself is determined by the propagating modes and their transmission.

The weak-coupling insulating regimes exhibit a different low-energy response. At $(t_1,t_3)=(1.5,0.2)$, the conductance vanishes over a finite interval around zero energy, consistent with the trivial insulating spectrum [Fig.~\ref{fig:conductance}(d)]. At $(t_1,t_3)=(0.5,0.2)$, by contrast, a narrow conducting window remains close to zero energy [Fig.~\ref{fig:conductance}(a)]. An energy scan with a step of $\delta E_F=10^{-4}t_2$ resolves a plateau near $2e^2/h$, as shown in the inset. This feature is barely visible on the energy scale of the main panel and differs markedly in width from the broader plateaus in the semimetallic regimes.

The restricted energy range of this conducting feature is consistent with the small bandwidth of the near-zero-energy branches resolved in Fig.~\ref{fig:topology_gamma0.5}(d). Finite transverse confinement provides a possible origin of their splitting and dispersion, although a systematic
size dependence is required to establish this interpretation.

\subsection{Experimental connections and possible realization}

Topolectrical circuits provide a concrete platform for exploring the spectral and boundary-state properties of the present model. At a suitable operating frequency, the circuit Laplacian can reproduce a tight-binding Hamiltonian up to an overall admittance factor \cite{Lee2018}. In particular, Zheng \textit{et al.} experimentally implemented a three-dimensional quadrupolar bulk semimetal whose effective in-plane intracell couplings take the form $\gamma_{x,y}+2\chi\cos k_z$ \cite{Zheng2022}. Its isotropic limit, $\gamma_x=\gamma_y=t_1$, corresponds to the stacked BBH Hamiltonian under the identification $t_3=2\chi$. This correspondence provides an experimental starting point for investigating the interlayer-driven evolution of the bulk nodes and hinge states.

Using the in-plane intercell coupling as the normalization scale, the circuit parameters can be related to the model
parameters through
\begin{equation}
t_1=\frac{C_1}{C_2}=\frac{L_2}{L_1},
\qquad
t_3=2\frac{C_3}{C_2}=2\frac{L_2}{L_3},
\label{eq:circuit_mapping}
\end{equation}
where $C_1=C_{1x}=C_{1y}$ and $L_1=L_{1x}=L_{1y}$ in the isotropic configuration. The reported bulk-semimetal circuit uses 
$C_1=C_2=3.3\,\mathrm{nF}$,
$C_3=1\,\mathrm{nF}$,
$L_1=L_2=100\,\mu\mathrm{H}$, and
$L_3=330\,\mu\mathrm{H}$ \cite{Zheng2022}.
These values correspond to $t_1=1$ and $t_3=2/3.3\simeq0.606$, placing the model in the HODSM-I region with bulk nodes at $(k_x,k_y,k_z)=(\pi,\pi,\pm\pi/2)$.

The same mapping suggests a route to exploring the parameter path studied in this work. For $t_1=0.5$, keeping $C_2=3.3\,\mathrm{nF}$ and $L_2=100\,\mu\mathrm{H}$ requires $C_1=1.65\,\mathrm{nF}$ and $L_1=200\,\mu\mathrm{H}$. The two predicted thresholds, $t_3=0.5$ and $t_3=1.5$, then correspond to $C_3/C_2=0.25$ and $0.75$, respectively. The representative component values in Table~\ref{tab:circuit_targets} sample the HOTI, HODSM-I, and HODSM-II regions. These values are proposed targets derived from the model mapping, rather than additional experimental results. The inductances are adjusted together with the capacitances to maintain $L_1C_1=L_2C_2=L_3C_3$.

\begin{table}[t]
\centering
\caption{
Proposed circuit component values for representative points
along the $t_1=0.5$ path.
The fixed components are
$C_2=3.3\,\mathrm{nF}$, $L_2=100\,\mu\mathrm{H}$,
$C_1=1.65\,\mathrm{nF}$, and $L_1=200\,\mu\mathrm{H}$.
The values follow from Eq.~\eqref{eq:circuit_mapping};
$L_3$ in the last row is rounded.
}
\label{tab:circuit_targets}

\begingroup
\normalsize
\renewcommand{\arraystretch}{1.35}

\begin{tabular*}{\columnwidth}
{@{\extracolsep{\fill}}lccc@{}}
\hline\hline
Region & $t_3$ & $C_3$ (nF) & $L_3$ ($\mu$H) \\
\hline
HOTI     & 0.2 & 0.33 & 1000  \\
HODSM-I  & 0.8 & 1.32 & 250   \\
HODSM-II & 1.8 & 2.97 & 111.1 \\
\hline\hline
\end{tabular*}

\endgroup
\end{table}

An experimental test would focus on how the nodal structure and the accompanying redistribution of hinge response change as the interlayer elements are varied. Spatially resolved voltage measurements, combined with momentum-space analysis and a calibrated circuit model, could identify the nodal projections and the momentum intervals that support hinge-localized modes; comparing corner and interior responses would further probe the boundary localization discussed in Sec.~\ref{3B}. Such tuning would thus test the predicted evolution from a fully gapped bulk to regimes with one and two pairs of bulk nodes, together with the reorganization of the hinge-state intervals.

A quantitative implementation must preserve the signed coupling pattern and compensate the diagonal admittance terms by appropriate grounding, including at open boundaries; component tolerances, parasitic couplings, and dissipation must also be assessed when resolving the predicted spectral features. The circuit correspondence concerns the lattice spectrum and the spatial structure of its modes, not the electronic Landauer conductance, so the 
$2e^2/h$ and $4e^2/h$ plateaus remain predictions of the coherent electronic transport model. Testing these values experimentally would require an electronic realization with suitable contacts and control of the Fermi energy.

Other artificial-wave platforms provide complementary experimental foundations: acoustic quadrupole insulators with engineered positive and negative couplings \cite{Qi2020}, three-dimensional acoustic quadrupolar surface semimetals probed by momentum-space spectroscopy and real-space visualization \cite{Ye2023}, and photonic higher-order Dirac semimetals with measured hinge dispersions \cite{Wang2022}. These results support the accessibility of related higher-order phenomena, although reproducing the specific interlayer coupling and two nodal regimes considered here would require a dedicated design.

\section{Conclusion}
\label{sec:conclusion}
In summary, we have shown how interlayer coupling governs the higher-order topology and longitudinal transport of a three-dimensional stacked BBH lattice. The orbital-dependent interlayer hopping acts as an effective intracell coupling, so that the system maps onto a family of two-dimensional BBH Hamiltonians parametrized by $k_z$. For $t_1>0$ and $t_3\geq0$, the bulk gap closes along 
$t_3=|1-t_1|$ and $t_3=1+t_1$, marking the entry into higher-order Dirac semimetallic regimes with one and two pairs of bulk nodes, respectively.

The momentum-resolved quadrupole moment locates the nontrivial two-dimensional slices and shows how their momentum intervals are reorganized once the second node pair appears. These intervals coincide with the low-energy rod spectra, and the near-zero-energy states are transversely localized, together supporting the higher-order bulk–hinge correspondence. The two parameter paths further show that the semimetallic regimes are accessible from both higher-order topological and trivial insulators, so that the nodal structure is not tied to a single starting phase.

The two-terminal conductance provides a complementary probe of this evolution. At weak coupling, 
$t_1=0.5$ gives a narrow conducting window around zero energy, whereas 
$t_1=1.5$ yields suppressed conductance over a finite low-energy interval. Along both paths, the HODSM-I and HODSM-II regimes exhibit low-energy plateaus near $2e^2/h$ and $4e^2/h$, respectively. Taken together, these results show that a single interlayer parameter controls the bulk nodal structure, the momentum range of the higher-order boundary states, and the low-energy transport response within one lattice model.

\section*{ACKNOWLEDGMENTS}
This work was supported by the National Natural Science Foundation of China (Grant No. 11574067).

    \end{document}